\documentclass[reprint, superscriptaddress, amsmath, amssymb, aps, prx, floatfix]{revtex4-2}

\usepackage{braket}
\usepackage{printlen} 
\usepackage{amsthm}
\usepackage{isotope}
\usepackage[
    per-mode=symbol,
    retain-zero-uncertainty=true
    ]{siunitx}
\DeclareSIUnit{\gauss}{G}
\DeclareSIUnit{\phonons}{phonons}
\usepackage{xcolor}
\usepackage{graphicx}
\usepackage{dcolumn}
\usepackage{bm}
\usepackage{hyperref}
\hypersetup{
pdftitle={Light shift induced cooling},
pdfauthor={Seubert et al},
pdfkeywords = {Optical Tweezers, cold atoms, cavity QED},
colorlinks=true, linkcolor=[RGB]{0,0,0}, citecolor=magenta, filecolor=[RGB]{0,0,0}, urlcolor=[RGB]{0,0,0}}

\usepackage{enumerate}
\usepackage{tikz}
\usepackage{dsfont}
\usetikzlibrary{quantikz}

\usepackage{subcaption}
\usepackage{ragged2e}
\DeclareCaptionJustification{justified}{\justifying}
\usepackage{etoolbox}
\usepackage[normalem]{ulem}

\makeatletter
\def\maketitle{
\@author@finish
\title@column\titleblock@produce
\suppressfloats[t]}
\makeatother
\newcounter{PRLsections}

\newcounter{PRLsubsections}[section]

\usepackage{xpatch}
\xpretocmd{\section}{\setcounter{PRLsubsections}{0}}{}{}

\usepackage{wasysym}
\usepackage[OT2,T1]{fontenc}
\DeclareSymbolFont{cyrletters}{OT2}{wncyr}{m}{n}
\DeclareMathSymbol{\Sha}{\mathalpha}{cyrletters}{"58}

\usepackage[innercaption]{sidecap}
\sidecaptionvpos{figure}{c}
\DeclareSymbolFont{yhlargesymbols}{OMX}{yhex}{m}{n} 
\DeclareMathAccent{\widehat}{\mathord}{yhlargesymbols}{"62}
\usepackage{multirow}
\usepackage{array}
\newcolumntype{L}[1]{>{\raggedright\let\newline\\\arraybackslash\hspace{0pt}}m{#1}}
\newcolumntype{C}[1]{>{\centering\let\newline\\\arraybackslash\hspace{0pt}}m{#1}}
\newcolumntype{R}[1]{>{\raggedleft\let\newline\\\arraybackslash\hspace{0pt}}m{#1}}

\usepackage{pgfplots}
\usepackage{pgf}

\newcommand{\be}{\begin{equation}} 
\newcommand{\ee}{\end{equation}}

\newtoggle{arXiv} 

\toggletrue{arXiv}      %
\begin{document}

\title{Light-shift-induced rapid near-ground-state cooling of an atom in an optical cavity}

\author{Matthias Seubert}
\affiliation{Max-Planck-Institute of Quantum Optics, Hans-Kopfermann-Strasse 1, 85748 Garching, Germany}
\author{Stephan Welte}
\affiliation{5. Physikalisches Institut and Center for Integrated Quantum Science and Technology, Universität Stuttgart, Pfaffenwaldring 57, 70569 Stuttgart, Germany}
\author{Lukas Hartung}
\altaffiliation{Present address: IonQ, Boston, MA, USA}
\affiliation{Max-Planck-Institute of Quantum Optics, Hans-Kopfermann-Strasse 1, 85748 Garching, Germany}

\author{Gerhard Rempe}
\affiliation{Max-Planck-Institute of Quantum Optics, Hans-Kopfermann-Strasse 1, 85748 Garching, Germany}
\author{Emanuele Distante}
\email[E-mail: ]{emanuele.distante@unifi.it}
\affiliation{Dipartimento di Fisica e Astronomia, Università degli Studi di Firenze, Via G. Sansone 1, 50019 Sesto Fiorentino, Italy}

\begin{abstract}
\medskip \noindent

\noindent Quantum technologies based on neutral atoms coupled to optical cavities require efficient cooling and precise positioning of individual atoms within the cavity mode. However, cooling is often hindered by the restricted optical access imposed by the cavity geometry. Here, we demonstrate a fast and robust cooling technique that requires nothing more than an optical lattice in combination with a longitudinal, far-detuned, elliptically polarized laser beam and a transversal, near-resonant pump beam. We achieve efficient cooling to near the motional ground state, reaching mean occupations as low as $\bar{n}\simeq0.23$ with a cooling time constant below \SI{200}{\micro\second}. As a direct consequence, the trapping lifetime increases by a factor of 2.5 and the atom remains localized to a single trapping site, reducing the site-to-site hopping rate by at least two orders of magnitude. Our method remains effective over a wide parameter range and does not depend on the presence of an optical cavity, suggesting applicability to experimental platforms other than cavity setups. Combined with conventional polarization-gradient cooling, our scheme enables fast and efficient three-dimensional cooling of neutral atoms in small-mode-volume optical cavities and provides a key enabling tool for cavity–based quantum technologies.

\end{abstract}

\maketitle 

\section{Introduction} 

\noindent 
Atom–cavity quantum electrodynamics (QED) has become a leading platform for modern quantum technologies \cite{reiserer_cavity-based_2015, covey_quantum_2023}. This stems from the fact that a small-mode-volume, high-finesse optical cavity enables a strong, reliable interaction of a single atom with a single cavity photon. This interaction is central to both fundamental studies of light–matter coupling \cite{haroche2013} as well as key applications, such as quantum memories \cite{specht2011} and repeaters \cite{langenfeld2021, krutyanskiy2023} for quantum networks \cite{wehner_quantum_2018}, and photon-mediated quantum gates \cite{duan2004, daiss2021, grinkemeyer2025} particularly suited to distributed quantum computing \cite{harry_buhrman__hein_rohrig_distributed_nodate,monroe_large-scale_2014}. To fully exploit this potential, however, one must achieve precise control over both the internal and motional states of the atom inside the cavity—ideally cooling it close to its motional ground state to suppress decoherence and maximize the cavity-coupling constant \cite{reiserer2013, urunuela2020}.

\begin{figure}[t]
    \centering
    \includegraphics[width=1\columnwidth]{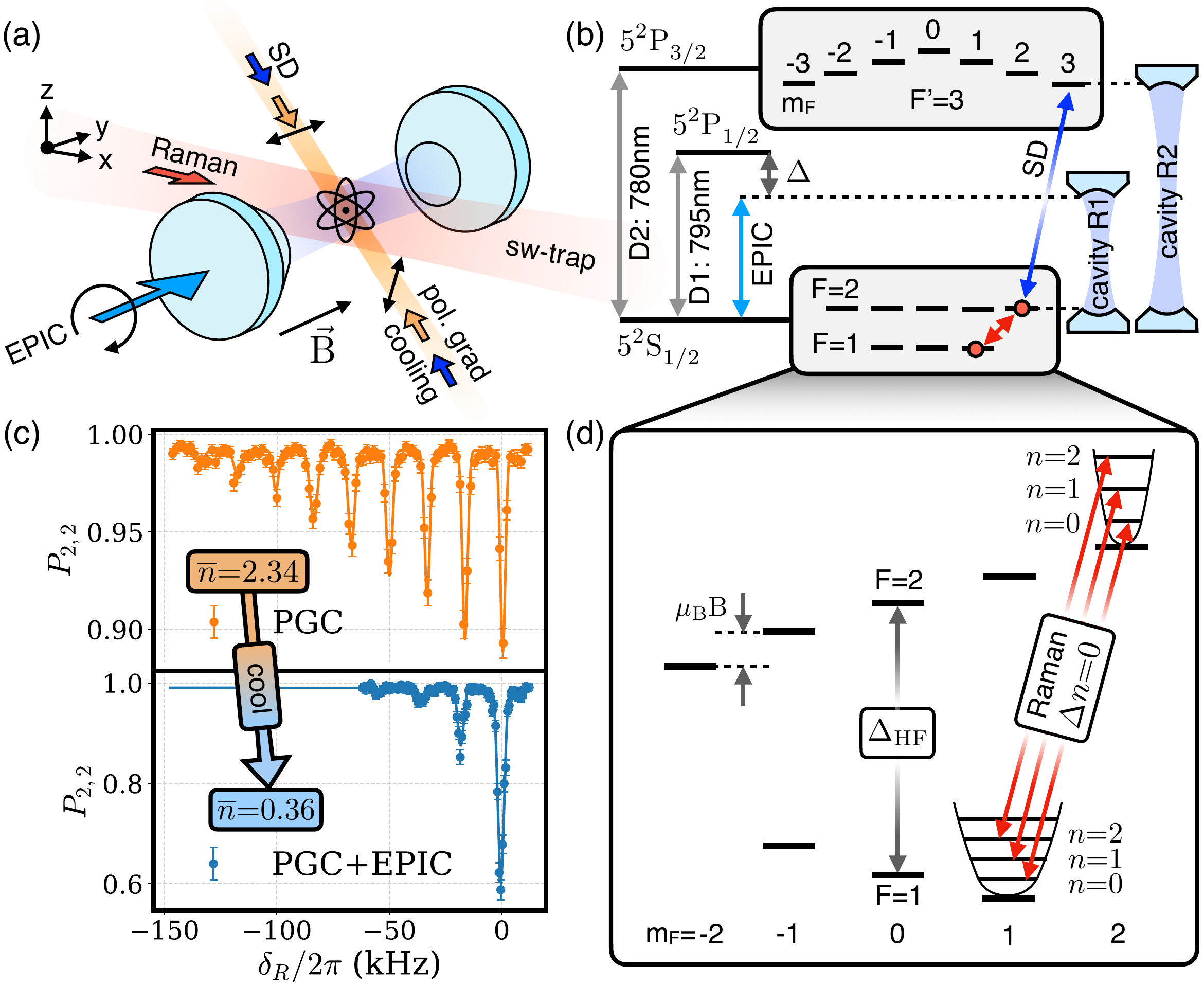}
   \caption{(a) A single atom at the center of an optical cavity. The cavity mirrors are depicted as conical, light-blue shapes. From the diagonal direction, we apply two counter-propagating $lin \perp lin$ polarized beams for polarization-gradient cooling, shown in orange. Additionally, we apply state detection light, shown in dark blue, along this direction, that is on only during the motional state detection phase and plays no role in the cooling process. The new cooling beam on the cavity axis is highlighted in light blue. The cavity also sustains, along the same axis, an intra-cavity standing wave at $770.95~\mathrm{nm}$ (not shown), which confines the atom along the cavity axis and stabilizes the cavity length. (b) Level scheme of the $D_2$ line of \isotope[87]{Rb}. The red double arrow indicates Raman transitions. The resonances R1 and R2 indicate two resonances of the same cavity. (c) Cooling data with polarization-gradient cooling (orange) and additionally with the EPIC on-axis cooling beam (blue). (d) Zoom into the hyperfine structure of the $\text{F}{=}1$ and $\text{F}{=}2$ manifolds. The motional quantum number $n$ labels the vibrational states along the cavity axis. $\Delta n{=}0$ transitions are driven with Raman light, indicated by the red arrows.}
    \label{fig:Fig1}
\end{figure}

Achieving such control is technically challenging because the small mode volume required for strong atom–photon coupling severely restricts optical access, limiting the applicability of established laser-cooling techniques \cite{chu1998, cohen1998, phillips1998, metcalf1999}, particularly along the symmetry axis of a Fabry-Perot cavity. An additional difficulty arises from the cavity field itself, which exerts strong forces on the atom even for few intra-cavity photons \cite{Pinkse2000}. These forces can in principle provide cavity-assisted cooling \cite{Vuletic2000}, but their effect depends sensitively on the atom–cavity–laser detunings. While robust cooling is well established in far-detuned, approximately dispersive regimes \cite{horak1997, nusmann_vacuum-stimulated_2005, murr2006}, and can also occur for suitably chosen near-resonant parameters \cite{maunz_cavity_2004}, other near-resonant configurations lead instead to strong heating \cite{doherty1997}. This sensitivity is particularly problematic because many cavity-QED protocols for quantum technologies operate close to resonance, where heating can limit the atomic lifetime within the cavity mode.

A possible solution is sideband cooling \cite{monroe1995}, which can also be realized along the cavity axis and enables cooling of a single atom close to the motional ground state in all three spatial directions \cite{reiserer2013}. This requires resolving the motional sidebands, either with Raman transitions, as in Refs.~\cite{reiserer2013, urunuela2020}, or with the cavity itself, a scheme known as resolved-sideband cavity cooling~\cite{leibrandt2009, wang2025}. The latter requires a cavity linewidth smaller than the trap frequency. Such a narrow-band cavity is incompatible with the high-bandwidth cavities needed for fast and efficient photon emission in quantum networks~\cite{reiserer_cavity-based_2015, urunuela2020}, such as our cavity, where the cavity decay rate exceeds the axial trap frequency. Furthermore, resolving the motional sidebands makes both methods intrinsically slow, with cooling times of several milliseconds or longer. Another route is feedback-based cooling, which has been used to suppress transverse motion of a single atom in a cavity and, in a continuous parametric implementation, also to cool the much faster axial motion \cite{kubanek2009, koch2010, sames2018}. While highly effective, these techniques rely on continuous position readout and real-time feedback control. A different approach exploits cross-dimensional mixing of the vibrational modes in an optical lattice leading to a rotation of the normal modes by $45^\circ$ \cite{neuzner2018}. This rotation allows cooling applied along a single lattice direction to simultaneously cool both motional modes. However, this mechanism relies on operating close to the degeneracy point of the trap frequencies and therefore only provides efficient cooling in spatial regions where this condition is fulfilled. Alternatively, cooling along the cavity axis can be obtained from the small cavity-axis projection of the polarization-gradient cooling (PGC) beam \cite{dalibard_1989}, which is applied nearly transversely to the cavity axis. This latter approach is experimentally simple and robust, and it was employed in our previous works, such as \cite{daiss2021}. However, the small axial projection makes the resulting axial cooling inefficient. Consequently, none of these approaches offers a comparably simple and fast route to robust axial cooling that is both broadly applicable across experimental conditions and effective under near-resonant cavity-QED operation.

In this work, we report a new cooling mechanism that is independent of cavity-QED effects, making it applicable across a broad range of experimental platforms and, in particular, compatible with cavity-QED setups both far-off and near resonance. We demonstrate that a weak, circularly polarized, either strongly red- or blue-detuned beam injected along the cavity axis combined with a transverse pump enables efficient axial cooling, as demonstrated here for a single atom trapped in a two-dimensional optical lattice within an optical cavity. The additional beam induces a vectorial light shift of the atomic ground state, with a magnitude of $|m_F|\times$ \SI{8.4}{\micro\K} for an effective intra-cavity power of $0.4~\mathrm{mW}$, where $m_F$ denotes the magnetic quantum number of the hyperfine ground-state manifold and the sign of the shift is set by the handedness of the circular polarization (see Appendix~E for the full expression). When combined with standard polarization-gradient cooling applied in the transverse plane, this shift enables near ground-state cooling of the axial motion, reaching a mean occupation of $\bar{n}\simeq0.23$ with a cooling time constant below \SI{200}{\micro\second}. This cooling method is faster than Raman sideband cooling, whose speed is intrinsically limited by the trap frequency, and more than an order of magnitude faster than transverse PGC alone. Additionally, it is experimentally simple to implement and robust, requiring minimal additional resources and exhibiting little sensitivity to experimental parameters. Notably, the observed cooling does not arise from photon scattering of the additional beam, which is as low as $\sim10^{2}~\mathrm{s}^{-1}$, nor from standard cavity cooling, which is negligible at the employed detuning and intensity. Instead, it relies on the vectorial light shift induced by circular polarization, as confirmed by the disappearance of the effect for linear polarization. As a direct consequence, the atomic lifetime increases to \SI{99}{\second}, and the atom remains localized on a single lattice site throughout the trapping duration. Without this cooling, the lifetime is reduced to \SI{40}{\second} and hopping between lattice sites occurs on a timescale of $\sim$\SI{7}{\second}. This suppression of axial motion and hopping was a key ingredient in the realization of large atomic registers in optical cavities \cite{hartung2024}, supporting future cavity-based quantum technologies.

\begin{figure}[t]
    \centering
    \includegraphics[width=1.0\columnwidth]{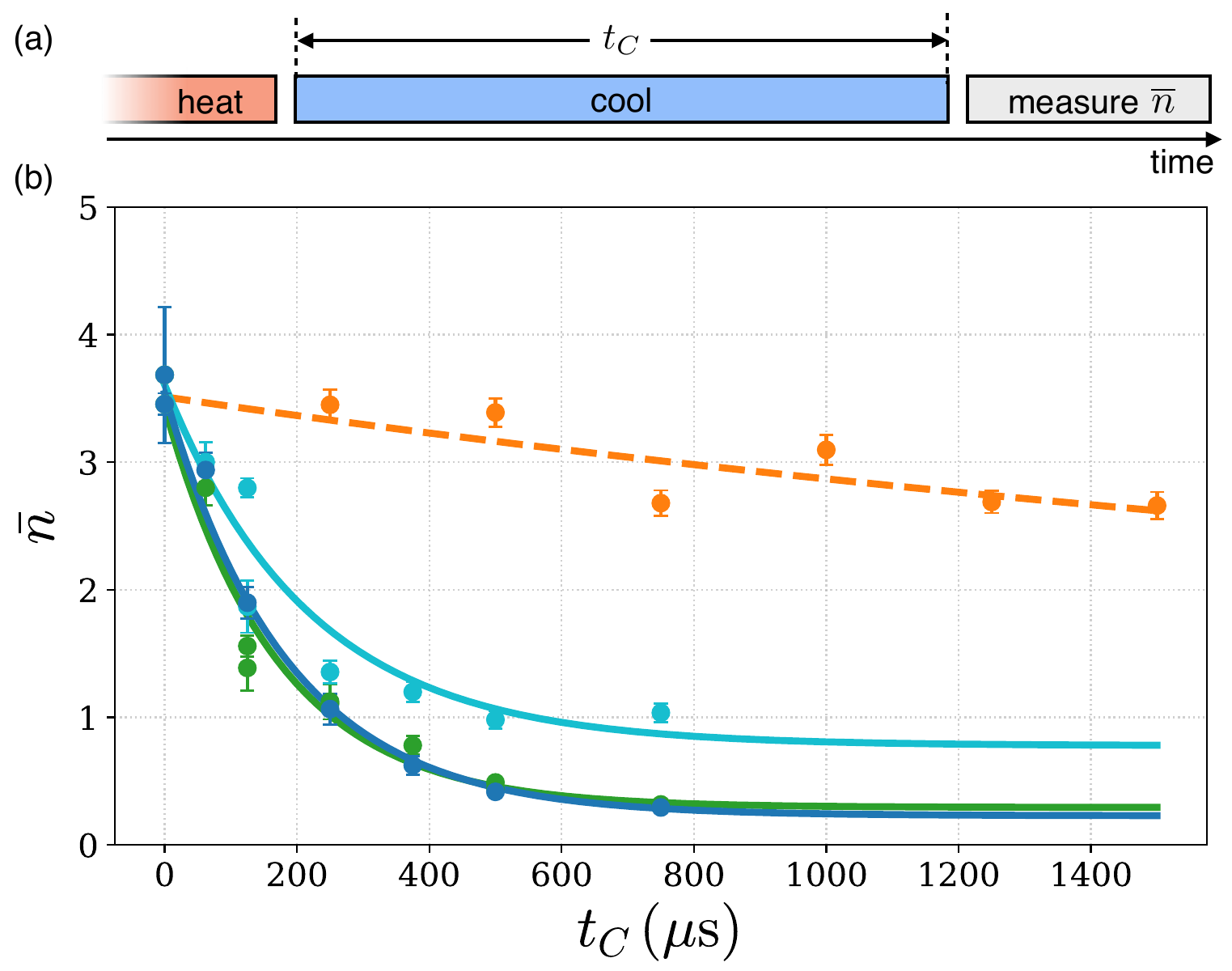}
    \caption{(a) Timing sequence of the experiment. The cooling light is applied for a time $t_C$ after the atom is initially heated up. After the cooling, we measure $\overline{n}$. (b) The orange data points show the cooling rate obtained with PGC alone. The green, cyan, and blue data points illustrate the effect of the EPIC scheme. For the green and cyan data points, the EPIC beam is red-detuned by $\Delta_\mathrm{EPIC}=\SI{-297.8}{\giga\hertz}$, with effective circulating powers of $P^{(e)}_\mathrm{EPIC}=\SI{0.4}{\milli\watt}$ and $\SI{1.6}{\milli\watt}$, respectively. For the blue data point, the EPIC beam is blue-detuned by $\Delta_\mathrm{EPIC}=\SI{313.6}{\giga\hertz}$ with an effective intra-cavity circulating power of $P^{(e)}_\mathrm{EPIC}=\SI{0.4}{\milli\watt}$.}
    \label{fig:Fig2}
\end{figure}
\noindent 

\section{Experimental Setup}\label{sec:setup}

We use the setup described in \cite{hartung2024, seubert2025}, schematically shown in Figure~\ref{fig:Fig1}, where a single \textsuperscript{87}Rb atom is trapped at the center of a high-finesse Fabry–Pérot optical cavity. The cavity consists of two highly reflective mirrors with transmissions of $\text{T}_{\text{IN}} = 4~\mathrm{ppm}$ and $\text{T}_{\text{OC}} = 92~\mathrm{ppm}$, and round-trip losses of $7~\mathrm{ppm}$, resulting in a finesse of $\text{F} = 6.1 \times 10^{4}$. 
A single atom is confined at the cavity center by two orthogonal standing-wave optical traps. A red-detuned $1064~\mathrm{nm}$ standing-wave trap propagating along $x$, with a waist of ${\approx}13~\mu\mathrm{m}$ and linearly polarized along $y$, provides trap frequencies $\omega_{x} = 2\pi \times 580~\mathrm{kHz}$ and $\omega_{z} = 2\pi \times 11~\mathrm{kHz}$, along $x$ and $z$ respectively. A blue-detuned intra-cavity standing wave at $\lambda_{\mathrm{blue}} = 770.95~\mathrm{nm}$ provides confinement along the cavity axis ($y$) and simultaneously stabilizes the cavity length. A transmitted power of $P_{770} = 6.17~\mathrm{\mu W}$ corresponds to an effective intra-cavity power of $P_{770}^{(e)} = P_{770}/T_{\mathrm{OC}} = 67~\mathrm{mW}$, yielding a trap frequency of $\omega_{y} = 2\pi \times 380~\mathrm{kHz}$. The polarization of the $770.95~\mathrm{nm}$ field is kept fixed within each experimental sequence. It is slightly elliptical for all measurements involving thermometry (see Appendix~D). For the measurements of Fig.~\ref{fig:Fig3}, it is linear along one of the polarization eigenaxes of the cavity, at $45^\circ$ to the $x$ axis, so that it is not modified by the cavity birefringence.

The atom is cooled by PGC using two counter-propagating beams in a $lin \perp lin$ polarization configuration, oriented predominantly transverse to the cavity axis, with a total intensity of $67.2~\mathrm{mW/cm^2}$ and red-detuned by $87~\mathrm{MHz}$ from the trap-shifted $\ket{5S_{1/2},F=2,m_F=2}\rightarrow\ket{5P_{3/2},F'=3,m'_F=3}$ transition. Repump light on the $F=1\rightarrow F'=2$ transition, red-detuned by $74~\mathrm{MHz}$ from the trap-shifted transition, is applied simultaneously in the same $lin\perp lin$ configuration, overlapped with the PGC beams (waist $75~\mu\mathrm{m}$, power ${\approx}1~\mu\mathrm{W}$).
This efficiently cools motion in the $x$–$z$ plane, reaching a temperature of ${\approx}13~\mu\mathrm{K}$ along the strongly confined $x$ direction, as measured by Raman sideband spectroscopy in a similar trap \cite{reiserer2013}, which for our trap frequency $\omega_x$ corresponds to $\bar{n}_x\approx0.14$, close to the motional ground state. Along the cavity axis, however, the PGC beams have negligible wave-vector projection, leaving residual motion of $\bar{n}_y>1$, which can increase due to intra-cavity power fluctuations from imperfect cavity locking. Consequently, we focus on measuring and reducing the temperature along the cavity axis. Unless stated otherwise, all measurements are performed in the absence of an applied magnetic field ($B\simeq0$).

\subsection{Atomic temperature measurement}

We use a simple, non-destructive method \cite{neuzner2016} to measure the atomic temperature along the cavity axis, as an alternative to sideband spectroscopy. This technique (see Appendix) relies on making the intra-cavity trapping field slightly elliptically polarized. This induces a vectorial light shift of the atomic energy levels, which makes the trap frequencies $\omega_{F,m_F}$ weakly dependent on the internal state $\ket{5S_{1/2},F,m_F}$. Consequently, the hyperfine transition frequencies between $\ket{F=1,m_F}$ and $\ket{F=2,m_F}$ depend on the motional quantum number $n$ (here $n \equiv n_y$ and we drop the redundant $5S_{1/2}$ label). Restricting the analysis to transitions that preserve the motional state ($\Delta n=0$), the transition frequency is
\begin{equation}
\Delta f_{m_F,m_F^\prime}(n) = \Delta_{\mathrm{HF}} + \left(n+\tfrac{1}{2}\right)\frac{\omega_{2,m_{F}'} - \omega_{1,m_{F}}}{2\pi},
\end{equation}
where $\Delta_{\mathrm{HF}} = 6.835~\mathrm{GHz}$ is the ground-state hyperfine splitting. Each motional state $n$ therefore, appears at a distinct frequency, producing a set of resolvable peaks in the spectrum.
The amplitude of each peak $a_n$ is proportional to the occupation probability, and the mean motional quantum number is then obtained as
\begin{equation}
\bar{n} = \frac{\sum_{n} a_{n} n}{\sum_{n} a_{n}}.
\label{eq:nbar}
\end{equation}

An example of such a measurement is shown in Figure~\ref{fig:Fig1}(c). We first probabilistically prepare the atom in the $\ket{F=2,m_F=2}$ state using cavity-assisted state preparation (see Appendix). This method uses the cavity transmission as a heralding signal and induces negligible heating (see Appendix~B). To record the spectrum, we transfer population from $\ket{F=2,m_F=2}$ to $\ket{F=1,m_F=1}$ using two Raman beams co-propagating along the $x$ axis. The Raman beams drive only transitions with $\Delta m_F=\pm1$ (see \cite{hartung2024} for detailed description) and, because they are co-propagating, impart negligible momentum along the cavity axis, thereby coupling exclusively to motional carrier transitions with $\Delta n=0$, as shown in Figure~\ref{fig:Fig1}(d). The spectrum is obtained by scanning the two-photon Raman detuning $\delta_R$, defined relative to the $\ket{F=2,m_F=2,n=0}\rightarrow\ket{F=1,m_F=1,n=0}$ transition, and measuring after each Raman pulse the $\ket{F=2,m_F=2}$ state population $P_{2,2}$ via cavity-enhanced fluorescence detection (see Appendix). The Raman pulse has a duration of $500~\mu\mathrm{s}$, with a Rabi frequency kept well below the inverse pulse duration to avoid saturation. The resulting spectrum consists of a series of evenly spaced resonances corresponding to different motional states. In the example shown, the peaks are separated by $16.84~\mathrm{kHz}$, in good agreement with the expected value of $16.1~\mathrm{kHz}$ calculated for the effective intra-cavity power $P_{770}^{(e)} = 67~\mathrm{mW}$ and the intra-cavity polarization used during thermometry (see Appendix). The amplitude of each peak $a_n$ yields the population of the corresponding motional state, from which the mean motional quantum number  $\bar{n} = 2.34 \pm 0.08$ is extracted using Eq.~\ref{eq:nbar}.

\subsection{EPIC - Elliptical Polarization Induced Cooling}

\begin{figure*} [t]
    \centering
    \includegraphics[width=1.0\textwidth]{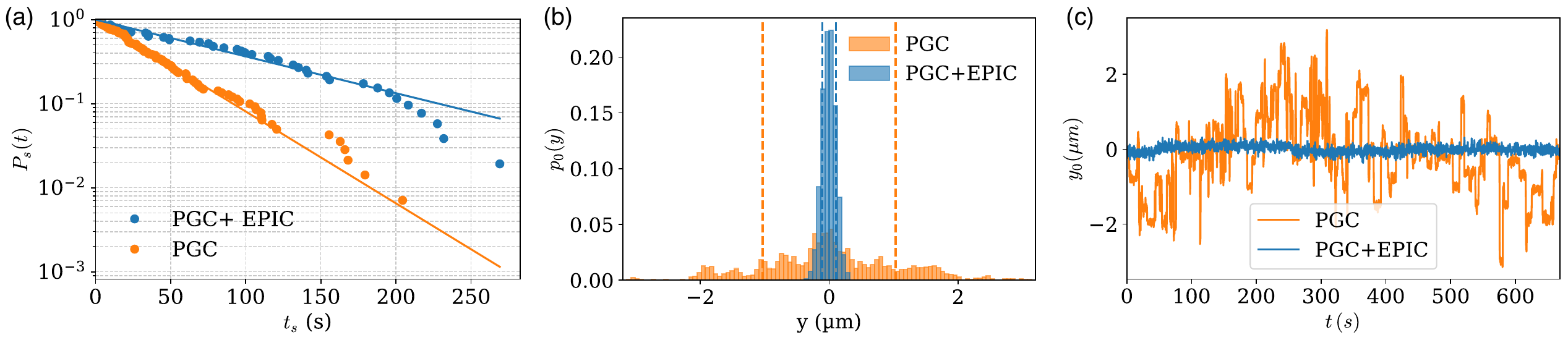}
    \caption{(a) Atomic survival probability $P_s(t)$ for the two different cooling schemes, PGC alone (orange) and PGC combined with EPIC (blue), indicating the probability of finding a single atom inside the cavity a time $t$ after loading. The data are fitted with exponential decays (solid lines), yielding trapping times of $40 \pm 4~\mathrm{s}$ and $99 \pm 17~\mathrm{s}$ for PGC alone and for PGC combined with EPIC, respectively. The uncertainties are obtained by bootstrap resampling of the 140 and 51 atoms of the two data sets. The lifetime increases by approximately a factor of 2.5 when EPIC is applied. (b) Spatial distribution of a single atom along the cavity axis for the two cooling schemes. The dashed lines represent the intervals defined by one standard deviation on either side of the mean of the distributions, shown in the corresponding colors. (c) Atom position as a function of time $t$ for the two different scenarios. The new cooling scheme drastically reduces the atom hopping rate.}
    \label{fig:Fig3}
\end{figure*}

We now describe our simple and efficient cooling mechanism, which we refer to as \emph{\textbf{e}lliptical–\textbf{p}olarization–\textbf{i}nduced \textbf{c}ooling} (EPIC). The scheme relies on applying a weak circularly polarized beam along the cavity axis, far-detuned from the atomic transition. In the example in Figure \ref{fig:Fig1}(c), the EPIC beam is red-detuned by $2\pi\times\Delta_\mathrm{EPIC} = 2\pi\times(f_\mathrm{EPIC} - f_{\mathrm{atom}}) = -2\pi\times 297.8~\mathrm{GHz}$, from the $D_1$ line $\ket{5S_{1/2},F=2} \rightarrow \ket{5P_{1/2},F'=2}$ transition. Here $f_\mathrm{EPIC}$ denotes the EPIC beam frequency and $f_{\mathrm{atom}}$ the atomic transition frequency including the light-shift induced by 1064~nm standing-wave trap. The transmitted power of the beam measured after the cavity is $P_\mathrm{EPIC} = 36.89~\mathrm{nW}$, corresponding to an effective intra-cavity power of $P_\mathrm{EPIC}^{(e)} = 36.89~\mathrm{nW}/T_{\mathrm{OC}} = 0.4~\mathrm{mW}$. At this power, the EPIC beam induces a scalar light shift of $393~\mathrm{kHz}$ and a state-dependent vectorial light shift of $-m_F \times$ $174~\mathrm{kHz}$ for the $F=2$ manifold, and a scattering rate of $90~\mathrm{s^{-1}}$. The beam is applied only during the PGC phase, fully overlapping in time with the cooling light. 
After the PGC with EPIC phase, we measure $\bar{n}$ using the Raman-based thermometry technique described above and observe a pronounced reduction to $\bar{n} = 0.36 \pm 0.03$ (see Figure~\ref{fig:Fig1}(c)), indicating a strong additional cooling. Strikingly, the EPIC scheme is highly efficient, enabling near--ground-state cooling with a time constant below $200~\mathrm{\mu s}$. The cooling dynamics are shown in Figure~\ref{fig:Fig2}, where we plot $\bar{n}$ as a function of the cooling duration $t_C$ for PGC alone and for PGC combined with EPIC under various detunings and powers. To characterize the cooling rate, the atom is first heated by shining resonant light through the cavity, then recooled for a time $t_C$ either with PGC alone or with the addition of the EPIC beam, and finally $\bar{n}$ is measured. For this measurement, a small guiding magnetic field corresponding to a Larmor splitting of about $100~\mathrm{kHz}$ is applied in order to lift the Zeeman degeneracy and enable efficient preparation of the initial Zeeman state (see Appendix~F).

While PGC alone exhibits only a slow decay of $\bar{n}$, indicating inefficient cooling along the $y$ axis, the addition of the EPIC beam results in a rapid exponential decrease of $\bar{n}$ for both red- and blue-detuned configurations. Using red detuning ($\Delta_\mathrm{EPIC} = -297.8~\mathrm{GHz}$) or blue detuning ($\Delta_\mathrm{EPIC} = +313.6~\mathrm{GHz}$) with an intra-cavity power of $P_{\mathrm{EPIC}}^{(e)} = 0.4~\mathrm{mW}$, we extract exponential time constants of $170 \pm 9~\mathrm{\mu s}$ and $185 \pm 12~\mathrm{\mu s}$, respectively, reaching minimum mean occupations of $\bar{n} = 0.29 \pm 0.03$ and $\bar{n} = 0.23 \pm 0.03$. As we increase the EPIC beam power to $1.6~\mathrm{mW}$, both the decay time and final temperature increase slightly, to $219 \pm 21~\mathrm{\mu s}$ and $\bar{n} = 0.78 \pm 0.09$, respectively, but the EPIC scheme remains effective. The latter is taken for $\Delta_\mathrm{EPIC} = -297.8~\mathrm{GHz}$. This is faster than Raman sideband cooling, whose speed is intrinsically limited by the trap frequency, since it requires resolving the motional sidebands and proceeds through repeated cycles of sideband pulses and optical repumping. In Ref.~\cite{reiserer2013}, for instance, a three-dimensional ground-state probability of $(89\pm2)\%$ was reached after a cooling interval of $5~\mathrm{ms}$. Although a quantitative comparison depends on the initial conditions and trap frequencies, the EPIC time constants are more than an order of magnitude shorter than this interval. Furthermore, as detailed later, Figure \ref{fig:Fig2} data shows already that EPIC is robust against experimental parameters, operating efficiently for both red and blue detunings and across a wide range of powers, while remaining simple to implement. 

\section{EPIC on a single atom}

The impact of EPIC on the atomic motion is illustrated in Figure~\ref{fig:Fig3}(a)–(c). Figure~\ref{fig:Fig3}(a) shows the probability $P_s(t)$ of finding a single atom in the cavity after a given time $t$ after loading it. For PGC alone, $P_s(t)$ follows an exponential decay with a characteristic decay time of $40 \pm 4~\mathrm{s}$, while with EPIC beam applied at $\Delta_\mathrm{EPIC} = -297.8~\mathrm{GHz}$ and $P_{\mathrm{EPIC}}^{(e)} = 0.4~\mathrm{mW}$, the decay time increases to $99 \pm 17~\mathrm{s}$. This 2.5 fold enhancement directly demonstrates the substantial improvement in trapping lifetime provided by EPIC. We stress that this lifetime enhancement originates from cooling rather than additional conservative confinement induced by the EPIC beam. In fact, the EPIC beam-induced trap depth is only $U_{EPIC}/k_B = 36~\mu\mathrm{K}$, more than an order of magnitude smaller than the $U_{770}/k_B = 0.45~\mathrm{mK}$ provided by the $770~\mathrm{nm}$ trapping field.

Beyond extending the lifetime, EPIC also stabilizes the atomic position along the cavity axis. Suppressing residual motion between lattice sites is a critical requirement for most experiments, where precise atomic positioning is required. This is especially true for cavity QED experiments, in which the spatially-dependent interaction between the atoms and the cavity matters. To directly observe this stabilization, we record the atomic position along the cavity axis by imaging the atom using a large-NA objective. The histogram of the detected position for traces of $14.5$ and $11.2$ minutes, with PGC alone and with EPIC, respectively, is reported in Figure~\ref{fig:Fig3}(b). It shows a broad distribution when only PGC is applied, with a standard deviation of $\sigma_{y}^{(\mathrm{PGC})} = 1.03\pm0.01~\mathrm{\mu m}$, indicating frequent site-to-site motion. In contrast, when the EPIC beam is included, the atom remains localized within nearly a single camera pixel, and the distribution narrows down to $\sigma_{y}^{(\mathrm{EPIC})} = 0.106\pm0.002~\mathrm{\mu m}$.

Figure~\ref{fig:Fig3}(c) shows the atomic position as a function of time. We extract the site-to-site hopping rate, which is defined as the rate at which the atom moves by more than the intra-cavity lattice spacing of $385~\mathrm{n m}$. In the PGC-only case, we observe a hopping rate of $0.15~\mathrm{s^{-1}}$ ($9.0$ per minute), while with EPIC no hopping events are detected for over $671.7~\mathrm{s}$, corresponding to a rate below $1.5\times10^{-3}~\mathrm{s^{-1}}$. This demonstrates that EPIC suppresses atomic hopping by at least two orders of magnitude, yielding highly stable, long-lived confinement. A comparable lifetime enhancement and localization are also observed when the cavity is tuned far away from the atomic cooling transition (see Sec.~IV and Appendix~G). Such positional stability was a key prerequisite for realizing the cavity-based quantum-network register demonstrated in ~\cite{hartung2024, seubert2025}. 

\begin{figure}[h]
    \centering
    \includegraphics[width=1.0\columnwidth]{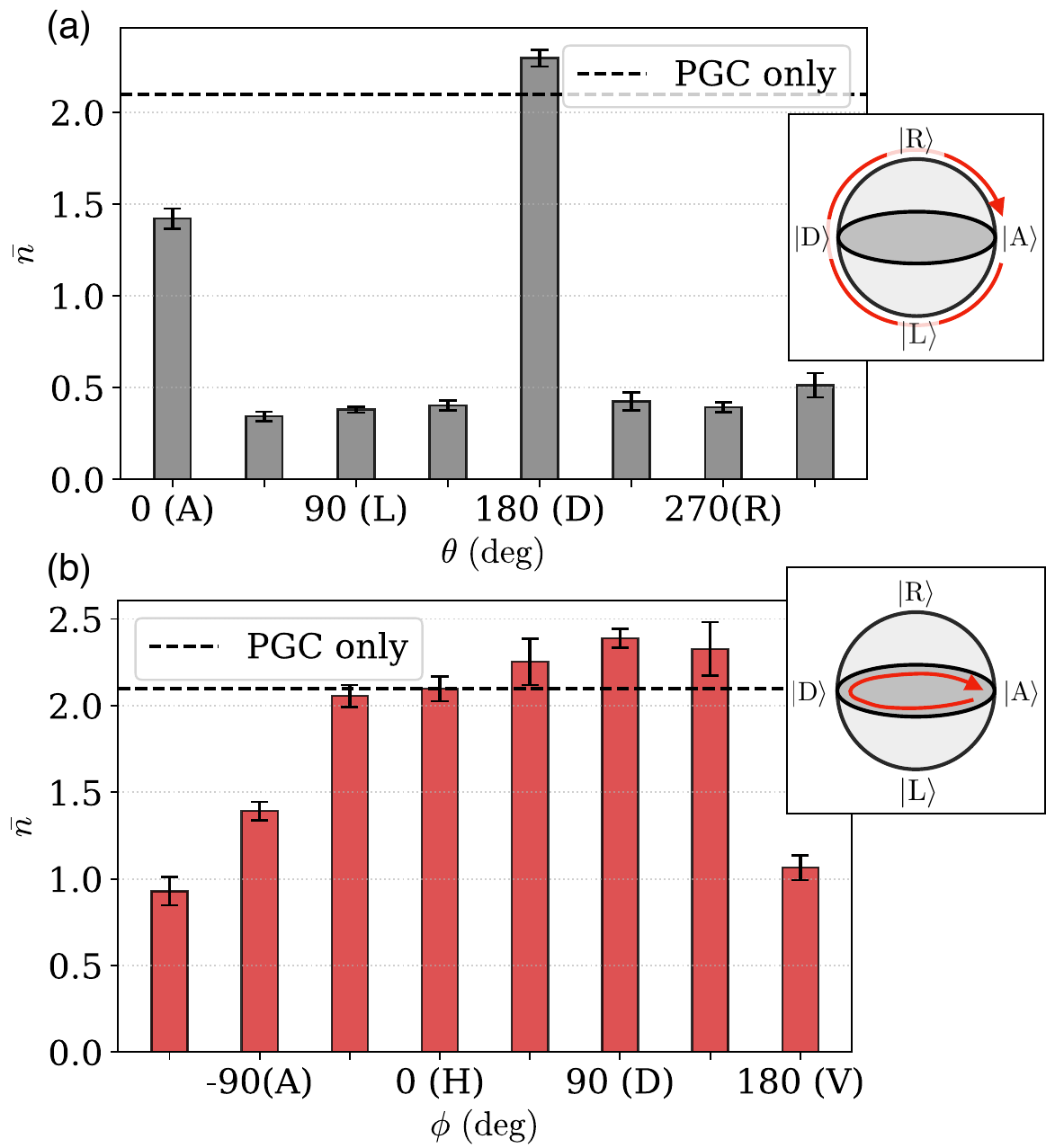}
    \caption{(a) When scanning the polarization of the EPIC beam along a longitude circle on the Poincaré sphere passing the $\ket{\text{R}}$ and $\ket{\text{L}}$ states, we observe good cooling performance as long as we have an elliptical component. (b) Scan of the EPIC beam polarization along the equator of the Poincaré sphere. In this case, purely linear polarization leads to a reduced performance of the EPIC scheme.}
    \label{fig:Fig4}
\end{figure}

\subsection{Polarization-dependence}\label{sec:polarization}
The influence of the beam polarization on the cooling performance is shown in Figure~\ref{fig:Fig4} (a),(b), where we plot $\bar{n}$ as a function of the EPIC beam polarization state measured with a polarimeter directly in front of the cavity. The atomic temperature decreases sharply once the polarization acquires a finite ellipticity, while purely linear polarization results in little or no cooling. The two circular polarizations yield comparable results, consistent with $\text{B}=0$ and thus of lack of a preferred quantization axis. These observations indicate that the cooling arises from the vectorial light shift generated by the circular components of the field, and that even a modest ellipticity is sufficient to trigger efficient cooling. We note that a small residual birefringence of the cavity (see Appendix) can slightly modify the polarization inside the mode volume, making an externally linear input beam weakly elliptical. The small variations in $\bar{n}$ observed near the linear polarization condition (see Figure~\ref{fig:Fig4}(b)) are attributed to this effect.

\subsection{Power-dependence}

\begin{figure}[h]
    \centering
    \includegraphics[width=0.9\columnwidth]{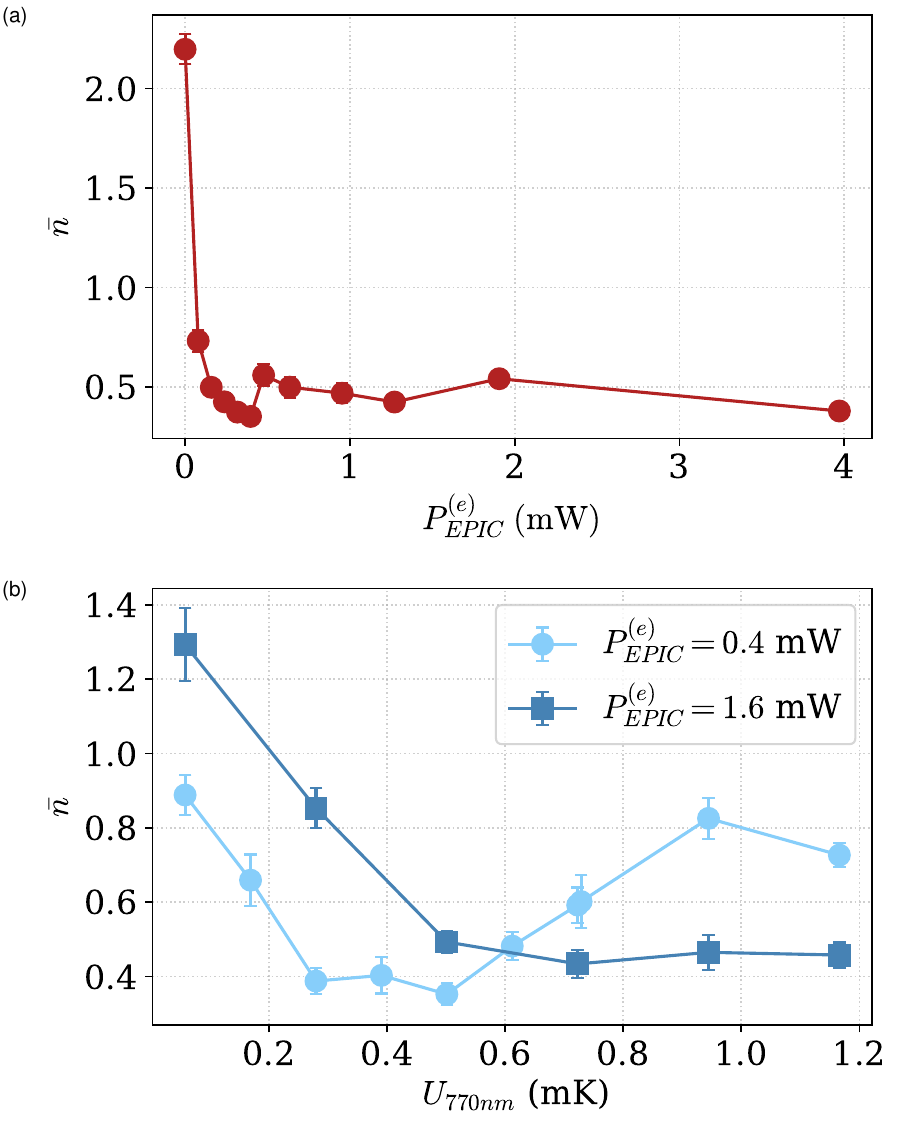}
    \caption{(a) Power-dependence of EPIC. We observe good cooling performance over a wide range of cooling powers of the EPIC beam. (b) For two different powers of the EPIC beam, we observe the depicted cooling performance as a function of the intra-cavity standing wave trap depth.}
    \label{fig:Fig5}
\end{figure}

Finally, we study the dependence of EPIC on power, as shown in Figure~\ref{fig:Fig5}. In Figure~\ref{fig:Fig5}(a), we vary the EPIC beam power at a fixed intra-cavity blue-trap power of $67~\mathrm{mW}$ and a red detuning $\Delta_\mathrm{EPIC} = -297.8~\mathrm{GHz}$. The cooling rapidly reaches its optimal performance once a moderate EPIC intensity is achieved and remains nearly constant. This differs from the increase of the final occupation observed at $1.6~\mathrm{mW}$ in Fig.~\ref{fig:Fig2}, which we attribute to the guiding magnetic field applied in that measurement, whereas the data in Fig.~\ref{fig:Fig5} are taken at $B\simeq0$. This demonstrates that the effect is largely insensitive to power fluctuations once the cooling rate exceeds the residual heating rate.

Figure~\ref{fig:Fig5}(b) presents a complementary measurement in which the intra-cavity-trap power is varied for two different EPIC powers, $P_\mathrm{EPIC}^{(e)} = 0.4~\mathrm{mW}$ (light blue) and $1.6~\mathrm{mW}$ (dark blue). At low intra-cavity-trap power, the confinement is weak and cooling efficiency is reduced, likely because the atom explores a larger fraction of the EPIC standing-wave field. As confinement increases, the cooling improves; however, for insufficient EPIC power, the temperature rises again at higher intra-cavity-trap powers, consistent with parametric heating from fluctuations of the deep trap. When $P_\mathrm{EPIC}^{(e)}$ is increased, this effect is suppressed, and strong cooling is recovered. Overall, the results demonstrate that the cooling performance is highly robust against power variations and stable across a wide range of experimental conditions.

\section{Discussion}

Despite the clear experimental signatures of fast cooling along the cavity axis, the microscopic mechanism underlying EPIC is not yet fully identified. The EPIC beam is far-detuned from atomic resonance ($|\Delta_{\mathrm{EPIC}}|\simeq 300~\mathrm{GHz}$) and induces only a very low photon-scattering rate of $\sim 90~\mathrm{s^{-1}}$, ruling out conventional Doppler-type cooling on this transition. Standard cavity-cooling mechanisms are likewise not applicable, as they require operation in the dispersive atom–cavity regime \cite{horak1997,nusmann_vacuum-stimulated_2005, murr2006}. In our experiment, one cavity mode is resonant with the atomic $D_2$ line, while the cavity mode addressed by the EPIC beam is detuned by $\Delta_\mathrm{EPIC}$ from the $D_1$ transition. Since cavity-cooling forces scale with the cavity-induced dispersive light shift $g^{2}/\Delta_\mathrm{EPIC}$, where $g$ is the atom–cavity coupling strength, this large detuning renders the effect negligible, as for our system the maximum atom-cavity coupling is $g=2\pi\times7.8~\mathrm{MHz}$. Quantitatively, the generalized cooperativity parameter~\cite{murr2006} reduces to $|C|\approx g^2/(\Delta_\mathrm{EPIC}\cdot\kappa)\approx 8\times10^{-5}$ , confirming that this interaction is entirely negligible. An alternative cavity cooling mechanism also operating in the dispersive regime relies on cavity-enhanced, velocity-dependent scattering of a transverse pump detuned from the cavity by a few cavity linewidths $\kappa$ \cite{nusmann_vacuum-stimulated_2005, murr2006}. In our experiment, however, the transverse pump is detuned from the cavity by $\Delta_c\approx35\,\kappa$, and the cavity remains resonant with the atomic $D_2$ transition. The corresponding Purcell enhancement is suppressed by the factor $\kappa^2/(\Delta_c^2+\kappa^2)\approx 10^{-3}$ at this detuning~\cite{murr2006}, making this effect negligible. These considerations show that EPIC does not rely on cavity-QED effects as the cavity only forms the EPIC standing wave and enhances its intensity. In free space, the same standing wave is obtained with a retro-reflected beam of ${\approx}0.4~\mathrm{mW}$ focused to a waist of ${\approx}30~\mu\mathrm{m}$, so that EPIC is directly applicable beyond cavity-QED setups. We confirm this experimentally by repeating the lifetime and position measurements with the cavity tuned $6.2~\mathrm{GHz}$ away from the $F=2\rightarrow F'=3$ cooling transition, where the closest atomic transition, $F=1\rightarrow F'=0$, is still detuned by about $100~\mathrm{MHz}$ ($40\,\kappa$). Also in this configuration we observe a strong lifetime enhancement and localization of the atom, comparable to those obtained with the resonant cavity (see Appendix~G).

Our data instead point to a mechanism linked to the vectorial light shift induced by the EPIC beam: cooling disappears for purely linear polarization, and substantial cooling is obtained already when the polarization acquires a small ellipticity.  A plausible interpretation is a Sisyphus-like process, in which the $m_F$-dependent EPIC potential provides the state-dependent hills and the PGC beams provide the optical pumping. The relevant energy scales are consistent with this picture: using the PGC scattering rate $\Gamma_\mathrm{PGC}\approx 4\times10^{5}~\mathrm{s}^{-1}$ (estimated from the beam parameters in Sec.~\ref{sec:setup}), of which a fraction of about one third changes $m_F$ and thus the EPIC potential, yielding an optical pumping rate of ${\approx}1.5\times10^{5}~\mathrm{s}^{-1}$, the EPIC potential range $U_0 = 4\delta_0\approx h\times 700~\mathrm{kHz}$, and the Lamb--Dicke Sisyphus cooling rate of Ref.~\cite{wineland1992}, one obtains a timescale of ${\sim}200~\mu\mathrm{s}$, consistent with the observed $170$--$220~\mu\mathrm{s}$. What remains an open question is the origin of the pumping asymmetry required for net cooling. The PGC can drive both $\Delta m_F = -1$ and $\Delta m_F = +1$ transitions, and they have opposite Sisyphus sign, the former removing energy and the latter depositing it, so that if neither is preferred, net cooling is zero.

Developing a complete theoretical description will require a model that treats the multilevel ground-state manifold and the coupled dynamics of optical pumping and motion in the combined EPIC+PGC fields. While such a theory is currently missing, the observed polarization dependence, the weak role of scattering, and the robustness for both red and blue EPIC detunings strongly support the conclusion that EPIC constitutes a vector-light-shift-enabled Sisyphus-type cooling mechanism compatible with near-resonant cavity QED operation.

\section{Conclusion}

To conclude, we have demonstrated a simple and robust cooling scheme for a single atom trapped at the center of an optical cavity, based on an elliptically polarized, far-detuned beam injected along the cavity axis. This EPIC scheme enables fast and efficient cooling of the axial motion, reaching mean motional quantum number as low as $\bar{n}\simeq0.23$ with a cooling time constant below $200~\mu\mathrm{s}$, faster than Raman sideband cooling and substantially outperforming PGC cooling alone.

As a direct consequence of this enhanced cooling, atomic trapping lifetime increases from $40~\mathrm{s}$ to $99~\mathrm{s}$ when EPIC is applied, while lattice site-to-site hopping is suppressed by at least two orders of magnitude, resulting in long-term localization of the atom on a single intra-cavity lattice site. These improvements are achieved despite the EPIC beam providing only weak conservative confinement, indicating that the effect arises from a pure cooling mechanism rather than additional trapping. In addition, the scheme is experimentally simple and very robust against experimental parameters.
In our implementation, EPIC was a key enabling ingredient for operating single atoms in intra-cavity optical tweezers and for realizing stable atomic registers in optical cavities \cite{hartung2024, seubert2025}. This method is directly applicable to the many other cavity-QED setups that have been recently developed, such as \cite{deist2022,yan2023,liu2023, shaw2026}.

Developing a complete theoretical description of the EPIC mechanism—capturing the interplay of vectorial light shifts, multilevel atomic structure, optical pumping, and atomic motion—remains an important open task and will be essential for fully understanding and optimizing this effect. A further open question is how EPIC extends to many atoms. In cavity cooling, atoms coupled to the same cavity mode are not independent of each other, and the cooling of many atoms differs from that of a single atom. Since our results indicate that EPIC does not rely on the atom--cavity interaction, we expect it to act on each atom individually and to remain effective in atomic arrays, as suggested by its use in the registers of Refs.~\cite{hartung2024, seubert2025}. A systematic study of the dependence on atom number is left for future work. More broadly, the EPIC scheme provides a practical and applicable route to fast motional control of neutral atoms in cavity-QED systems.

\section*{Acknowledgements}
\noindent We thank Florian Furchtsam, Markus Grasser, Johannes Siegl, and Thomas Wiesmeier for experimental assistance, as well as Mullai Sampangi Raman for his contributions to the FPGA programming. Additionally, we thank Stephan Dürr, Giacomo Lamporesi, Carlo Sias and Natalia Bruno for fruitful discussions.
This work was supported by the Bundesministerium f\"{u}r Forschung, Technologie und Raumfahrt through the projects QR.X (16KISQ019) and QR.N (16KIS2189), by the Deutsche Forschungsgemeinschaft under Germany’s Excellence Strategy (MCQST, Project No. 390814868), and by the European Union’s Horizon Europe research and innovation program via the project Quantum Internet Alliance (QIA, GA No. 820445). E.D. acknowledges financial support from the Max Planck-Harvard Research Center for Quantum Optics postdoctoral scholarship, from the 'laCaixa' Foundation through the Junior Leader fellowship ID100010434, code LCF/BQ/PI23/11970036, and from the Rita Levi Montalcini program Grant No. PGR21Q3ERW. S.W. acknowledges support from the Center for Integrated Quantum Science and Technology (IQST) and financial support from the German Research Foundation through Emmy Noether Grant No. WE 7554/1-1, and the Carl-Zeiss-Stiftung Center for Quantum Photonics (QPhoton).

\section*{Data availablity}
\noindent  The data underlying the figures are deposited at Zenodo [xy]. All other data needed to evaluate the conclusions in the paper are present in the main text.

\bibliographystyle{apsrev4-2}
\bibliography{references_atom_cooling.bib}
\clearpage
\section*{Appendix}

Throughout the Appendix, the quantum numbers $F$ and $m_F$ refer to the $5S_{1/2}$ ground state, and the primed ones, $F'$ and $m'_F$, to the $5P_{3/2}$ excited state, unless stated otherwise.

\subsection{Cavity specifications}
The experiment is performed in a high-finesse Fabry–Pérot cavity with a free spectral range of $\mathrm{FSR} = 308.996~\mathrm{GHz}$ and a length of $L = 485~\mathrm{\mu m}$. The mode waist of the fundamental-mode is $w_{C} = 29.6~\mathrm{\mu m}$. The cavity-QED parameters are $\{g_{0}, \kappa, \kappa_{\mathrm{out}}, \gamma\} = 2\pi \times \{7.8, 2.5, 2.3, 3\}~\mathrm{MHz}$, where $g_{0}$ denotes the vacuum Rabi frequency for the $\ket{5S_{1/2}, F=2, m_{F}=2} \leftrightarrow \ket{5P_{3/2}, F'=3, m_{F}'=3}$ transition, $\kappa$ and $\kappa_{\mathrm{out}}$ are the total and output-coupling cavity-field decay rates, and $\gamma$ is the atomic polarization decay rate.

\subsection{Cavity-assisted state preparation and measurement}  
The atom is prepared in the $\ket{F=2,m_F=2}$ state by tuning the cavity to the $\ket{F=2,m_F=2} \rightarrow \ket{F'=3,m_F'=3}$ transition and monitoring the transmission of a weak $\sigma^{+}$-polarized probe. When the atom occupies $\ket{F=2,m_F=2}$, normal-mode splitting suppresses the cavity transmission. Observing vanishing transmission therefore provides a heralding signal that projects the atom onto the $\ket{F=2,m_F=2}$ state. 

For measurements performed at zero magnetic field ($B\simeq0$), the probe pulse is kept short and weak so that the preparation is highly probabilistic. Experimental runs in which transmitted photons are detected are discarded, while runs with no detected transmission herald successful preparation. Because successful events correspond to strongly suppressed intra-cavity light, the motional state of the atom remains essentially unchanged. Owing to the large tensor light shift of the excited state, the cavity is resonant only with the $\ket{F=2,m_F=\pm2}\rightarrow\ket{F'=3,m'_F=\pm3}$ transitions. A $\sigma^{+}$-polarized probe is therefore suppressed only if the atom is in $\ket{F=2,m_F=2}$, where normal-mode splitting reduces the transmission to $1/(1+2C)^2\approx1.2\%$ of the empty-cavity value, with $C=g_0^2/(2\kappa\gamma)\approx4$. For any other ground state the probe is transmitted. We use a probe pulse of $10~\mu$s duration with a mean empty-cavity photon number of ${\approx}0.12$, corresponding to ${\approx}23$ detected photons for our detection efficiency of $67\%$, so that erroneous heralding of any other state occurs with negligible probability. For an atom in $\ket{F=2,m_F=2}$, the suppressed intra-cavity field leads on average to ${\approx}4$ scattered photons on the closed $\ket{F=2,m_F=2}\rightarrow\ket{F'=3,m'_F=3}$ transition during the probe, which leave the internal state unchanged. With a Lamb--Dicke parameter $\eta=\sqrt{\omega_\mathrm{rec}/\omega_y}\approx0.1$ along the cavity axis, where $\omega_\mathrm{rec}=2\pi\times3.77~\mathrm{kHz}$ is the recoil frequency of the $^{87}$Rb $D_2$ line, this increases the axial occupation by only ${\approx}0.04$. Since the axial wave packet (${\approx}37~\mathrm{nm}$ rms even for $\bar{n}\approx4$) is small compared to the $780~\mathrm{nm}$ cavity standing wave, the transmission suppression, and thus the heralding, is essentially independent of the motional state.

For the cooling-rate measurements presented in Figure~\ref{fig:Fig2}, a small guiding magnetic field is applied. In this case, the probing interval of the $\sigma^{+}$ light is extended and acts as an optical pumping stage, enabling highly efficient preparation of the initial Zeeman state. This preparation relies on photon scattering and can therefore modify the motional state of the atom; however, this effect is irrelevant for the measurements of Figure~\ref{fig:Fig2}, where the atom is intentionally heated before the cooling dynamics are recorded.

To measure the atomic population, we use cavity-enhanced fluorescence state detection. A pump laser orthogonal to the cavity axis resonant with the $\ket{F=2,m_F=2} \rightarrow \ket{F'=3,m_F'=3}$ transition (the same frequency at which the cavity is locked) drives fluorescence into the cavity mode. If the atom is in the $\ket{F=2,m_F=2}$ state, stimulated emission into the cavity produces a bright signal, whereas atoms in the $\ket{F=1,m_F=1}$ state remain dark. Photon counts integrated over $10~\si{\micro\second}$ provide a state-selective population measurement with a fidelity of $>99.5\%$. Notice that the resonant state detection laser is on only to detect the atomic states, and thus plays no role in the cooling process.

\subsection{Measuring the mechanical state}

The optical trapping potential created by the intra-cavity field arises from the AC Stark shift of the atomic ground states. For an atom in the state $\ket{5S_{1/2},F,m_F}$, the light shift induced by a monochromatic field with electric-field amplitude $E$ can be written as
\begin{equation}
\Delta E_{F,m_F} = -\frac{|E|^{2}}{4\hbar}
\left[
\alpha^{(s)}
-
\alpha^{(v)}_{F}\,
\mathrm{Im}(\epsilon_x^{*}\epsilon_z)\,
\frac{m_F}{F}
\right],
\end{equation}
where $\alpha^{(s)}$ and $\alpha^{(v)}_{F}$ denote the scalar and vector polarizabilities, respectively. The polarization of the intra-cavity trapping light is described by the complex unit vector $\boldsymbol{\epsilon}$, with $\epsilon_y=0$ since the light propagates along the $y$ axis.

For linearly polarized light the quantity $\mathrm{Im}(\epsilon_x^{*}\epsilon_z)$ vanishes, and the trapping potential is determined solely by the scalar polarizability. In this case all Zeeman sublevels experience the same potential. In contrast, for elliptically polarized light $\mathrm{Im}(\epsilon_x^{*}\epsilon_z)\neq0$, giving rise to a vectorial light shift that depends on the magnetic quantum number $m_F$. As a result, different Zeeman sublevels experience slightly different trapping potentials.

This state dependence modifies the harmonic trapping frequency, such that the trap frequency $\omega_{F,m_F}$ acquires a weak dependence on $m_F$. The energy of a combined internal–motional eigenstate therefore becomes $(n+\tfrac{1}{2})\hbar\omega_{F,m_F}$. Consequently, transitions between hyperfine ground states connect motional levels with different zero-point energies, and the transition frequency depends on the motional quantum number $n$.

We probe this effect by driving two-photon Raman transitions between the $\ket{F=2}$ and $\ket{F=1}$ manifolds using two laser beams propagating along the $x$ axis (see Figure~1 of the main text). The beams are frequency-shifted by $\Delta_{\mathrm{HF}}=6.835~\mathrm{GHz}$ and are linearly polarized along the $y$ and $z$ axes, respectively. With the quantization axis defined along the cavity axis ($y$), one Raman beam is $\pi$-polarized, while the other is a superposition of $\sigma^+$ and $\sigma^-$ polarizations, such that the Raman coupling drives only transitions with $\Delta m_F=\pm1$. Because the Raman beams are co-propagating, they impart negligible momentum along the cavity axis and therefore couple only motional carrier transitions with $\Delta n=0$.

For a given motional state $n$, the Raman resonance condition is therefore shifted by the difference between the trap frequencies of the initial and final Zeeman states. The corresponding Raman transition frequencies can be written as
\begin{equation}
f_{n} = \Delta_{\mathrm{HF}} + (n+\tfrac{1}{2})\frac{\omega_{2,m_{F}'} - \omega_{1,m_{F}}}{2\pi}, 
\end{equation}
where $\omega_{F,m_F}$ denotes the trap frequency for the respective Zeeman sublevel. Measuring the Raman resonance spectrum thus provides direct access to the motional-state population and enables thermometry of the atomic motion along the cavity axis without changing the motional states, constituting an effective and minimally invasive alternative to Raman sideband spectroscopy.

\subsection{Polarization of the intra-cavity trapping field used for thermometry}

The thermometry method described in the main text relies on a small vector light shift of the \SI{770.95}{nm} intra-cavity standing-wave trapping field. Consequently, the expected spacing between neighboring motional peaks depends not only on the trap power but also on the polarization state of this intra-cavity field. In particular, the relevant quantity is the degree of ellipticity, which determines the vector component of the AC Stark shift and thus the difference between the trap frequencies $\omega_{F,m_F}$ of different Zeeman states.

To characterize this polarization, we measure the polarization state of the light incident on the cavity with a polarimeter, which provides the azimuth angle $\psi$ and ellipticity angle $\chi$ of the polarization ellipse. From these angles, we reconstruct the Jones vector of a light field propagating along the cavity axis ($y$ direction) in the $\{\ket{H},\ket{V}\}$ basis as
\begin{equation}
\begin{pmatrix}
\epsilon_x \\[4pt]
\epsilon_z
\end{pmatrix}
=
\begin{pmatrix}
\cos\psi\,\cos\chi - i\,\sin\psi\,\sin\chi \\[4pt]
\sin\psi\,\cos\chi + i\,\cos\psi\,\sin\chi
\end{pmatrix},
\end{equation}
with $|\epsilon_x|^2+|\epsilon_z|^2=1$.

The cavity mirrors introduce a small birefringence between the diagonal ($D$) and anti-diagonal ($A$) polarization eigenmodes. We model this by the transformation
\begin{equation}
U_{DA}(\xi) =
\begin{pmatrix}
\cos\xi & i\sin\xi\\[4pt]
i\sin\xi & \cos\xi
\end{pmatrix},
\end{equation}
written in the $\{\ket{H},\ket{V}\}$ basis, where $2\xi$ is the phase retardance between the $D$ and $A$ polarizations. The intra-cavity polarization entering the thermometry model is therefore
\begin{equation}
\boldsymbol{\epsilon}^{(\mathrm{cav})}_{\mathrm{in}} = U_{DA}(\xi)\,\boldsymbol{\epsilon}_{\mathrm{in}}.
\end{equation}

For the data shown in Figure~\ref{fig:Fig1}(c), the input polarization of the \SI{770.95}{nm} trapping field is measured to be $(\psi,\chi)=(56.7^\circ,8.1^\circ)$. Using a fitted birefringence corresponding to $2\xi = 0.043\pi$, the polarization inside the cavity becomes $(\psi,\chi) = (57.6^\circ,6.5^\circ)$. This small ellipticity generates the vector light shift required for the thermometry method and produces the Zeeman-dependent trap frequencies responsible for the motional peak separation observed in Figure~\ref{fig:Fig1}. The same birefringence is included in the calculation of the expected peak spacing quoted in the main text.

\subsection{Numerical evaluation of the EPIC vectorial light shift}

\begin{figure} [t]
    \centering
    \includegraphics[width=1.0\columnwidth]{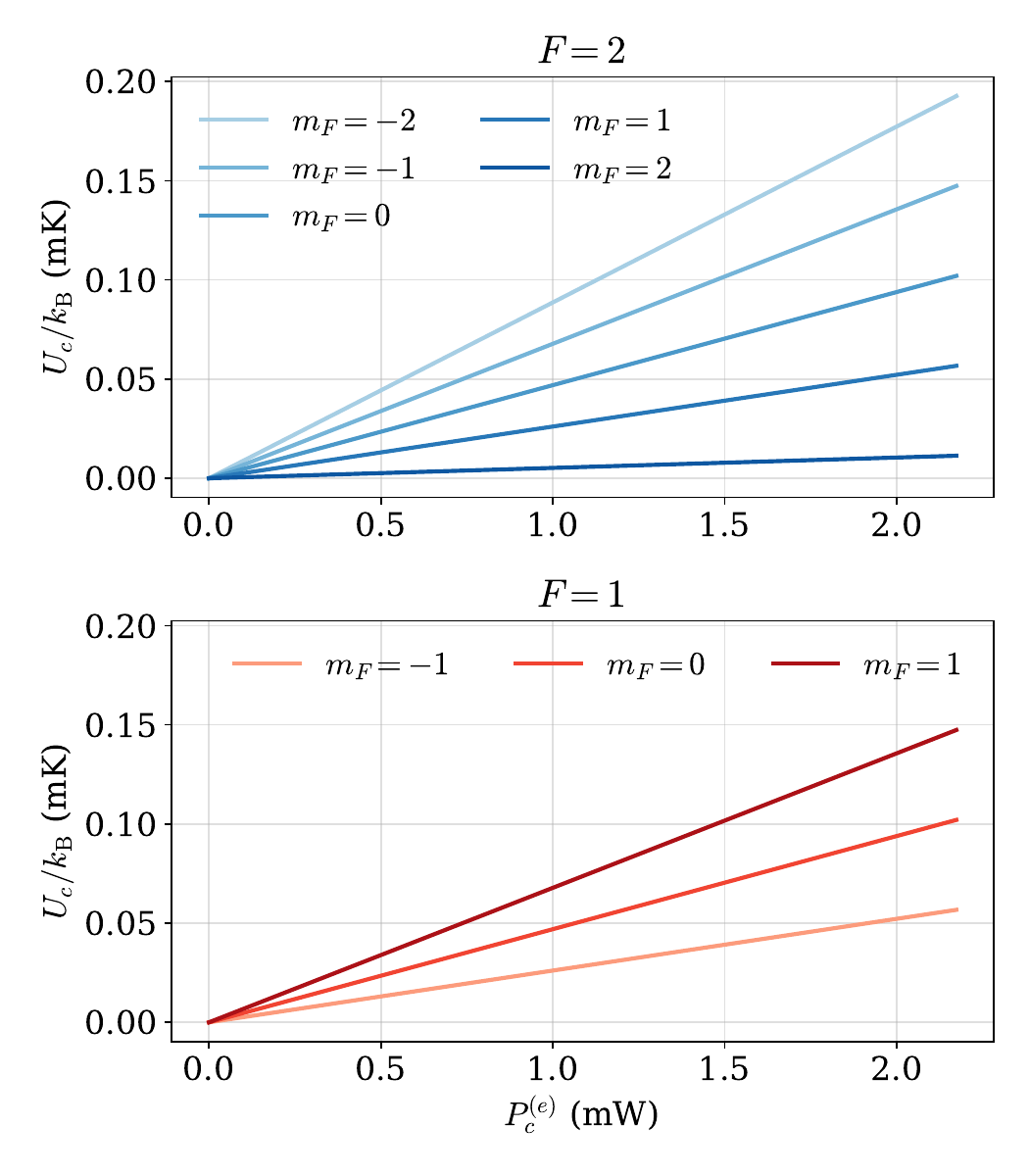}
    \caption{Light shift induced by the EPIC beam $U_c/k_B$ for the $5S_{1/2},F=2$ (top) and $5S_{1/2},F=1$ (bottom) manifold as a function of the effective EPIC power circulating inside the cavity $P_\mathrm{EPIC}^{(e)}$.}
    \label{fig:lightshift_vs_power}
\end{figure}

The curves shown in Figure~\ref{fig:lightshift_vs_power} are obtained by numerically evaluating the state-dependent trap depth for each Zeeman sublevel using the expressions introduced above. For a given wavelength $\lambda$, intra-cavity power $P$, and polarization vector $\boldsymbol{\epsilon}$, we compute the effective polarizability
\begin{equation}
\alpha_{\mathrm{eff}}^{F,m_F}
=
\alpha^{(s)}(\lambda)
-
\alpha_F^{(v)}(\lambda)\,
\mathrm{Im}\!\left(\epsilon_x^{*}\epsilon_z\right)\,
\frac{m_F}{F},
\end{equation}
where $\alpha^{(s)}$ is the fine-structure scalar polarizability and $\alpha_F^{(v)}$ the hyperfine vector polarizability for the corresponding $F$ manifold.

This effective polarizability enters the axial trap frequency
\begin{equation}
\omega_{F,m_F}
=
\frac{4\pi}{\lambda}
\sqrt{
\frac{2P}{\pi\epsilon_0 c\,w_0^2 T_{\mathrm{OC}}\,m}
\,\alpha_{\mathrm{eff}}^{F,m_F}
},
\end{equation}
from which the trap depth is obtained in the harmonic approximation as
\begin{equation}
U_{F,m_F}
=
\frac{m\,\omega_{F,m_F}^2}{2k^2},
\qquad
k=\frac{2\pi}{\lambda}.
\end{equation}
The resulting light shifts $U_{F,m_F}$ are finally expressed in units of $U/k_B$ and plotted as a function of intra-cavity power for all relevant Zeeman states.

\subsection{Cooling-rate measurement}
For the cooling-rate measurements of Fig.~\ref{fig:Fig2}, a guiding magnetic field along the cavity axis, corresponding to a Larmor splitting of about $100~\mathrm{kHz}$, is applied. Each experimental cycle starts with a $3~\mathrm{ms}$ interval in which PGC and repump light are applied together with $\sigma^{+}$-polarized light resonant with the $\ket{F=2}\rightarrow\ket{F'=3}$ transition injected through the cavity. This interval prepares the initial Zeeman state by optical pumping and, through photon scattering, heats the axial motion of the atom. The cooling light, either PGC alone or PGC combined with EPIC, is then applied for a variable time $t_C$ between $0$ and $1.5~\mathrm{ms}$, after which $\bar{n}$ is measured with the thermometry method described above. The data are fitted with $\bar{n}(t_C)=\bar{n}_\infty+(\bar{n}_0-\bar{n}_\infty)\,e^{-t_C/\tau}$, where $\tau$ is the cooling time constant and $\bar{n}_\infty$ the final occupation quoted in the main text.

\subsection{EPIC with the cavity detuned from the atom}

\begin{figure*}[t]
    \centering
    \includegraphics[width=1.0\textwidth]{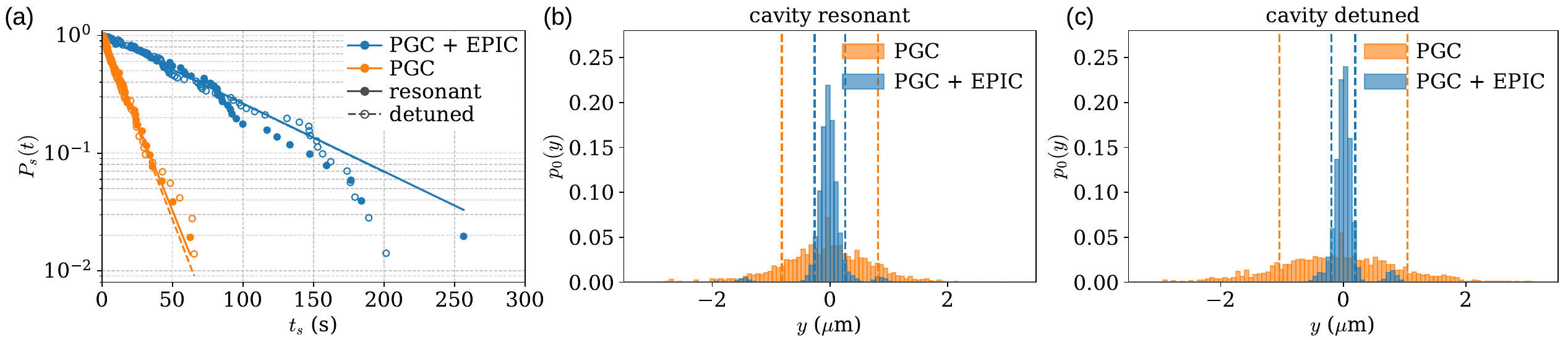}
    \caption{EPIC with the cavity resonant with and detuned from the atom. (a) Atomic survival probability $P_s(t)$ for PGC alone (orange) and PGC combined with EPIC (blue), with the cavity resonant with the $\ket{F=2,m_F=2}\rightarrow\ket{F'=3,m'_F=3}$ transition (filled symbols, solid lines) and tuned $6.2~\mathrm{GHz}$ from it, about $100~\mathrm{MHz}$ from the closest atomic transition (open symbols, dashed lines). The lines are exponential fits. (b) Spatial distribution of a single atom along the cavity axis for the two cooling schemes with the cavity resonant with the atom. The dashed lines indicate one standard deviation on either side of the mean. (c) Same as (b) with the cavity detuned from the atom.}
    \label{fig:FigS2}
\end{figure*}

To verify that EPIC does not rely on the resonant atom--cavity interaction, we repeat the lifetime and position measurements of Fig.~\ref{fig:Fig3} in two configurations of the cavity. In the first one, the cavity is resonant with the $\ket{F=2,m_F=2}\rightarrow\ket{F'=3,m'_F=3}$ transition, as in the rest of this work. In the second one, the cavity is tuned $6.2~\mathrm{GHz}$ (${\approx}2500\,\kappa$) to the blue of this transition, which is the one addressed by the PGC beams. The cavity then lies between the $D_2$ transitions starting from $F=2$ and those starting from $F=1$. The closest atomic transition is $F=1\rightarrow F'=0$, from which the cavity is red-detuned by about $100~\mathrm{MHz}$ ($40\,\kappa$), and the repump light is detuned from the cavity by more than $100\,\kappa$. Since the atom is in $F=1$ only for the short time needed to repump it, and the cavity is detuned by many linewidths also from these transitions, the atom--cavity interaction is strongly reduced compared to the resonant configuration used in the rest of this work. The EPIC beam addresses the same longitudinal cavity mode as in the rest of this work and therefore follows the cavity. It is red-detuned by $\Delta_\mathrm{EPIC}=-291.7~\mathrm{GHz}$ from the $D_1$ transition, compared to $-297.8~\mathrm{GHz}$ in the resonant configuration. All other parameters are identical in the two configurations, and the four data sets were recorded on the same day. In contrast to Fig.~\ref{fig:Fig3}, these measurements were performed in the presence of a magnetic field along the cavity axis, corresponding to a Larmor splitting of about $100~\mathrm{kHz}$, as for the measurements of Fig.~\ref{fig:Fig2}.

The results are shown in Fig.~\ref{fig:FigS2}. With the cavity resonant with the atom, we obtain trapping times of $14.6\pm2.5~\mathrm{s}$ for PGC alone and $75\pm11~\mathrm{s}$ for PGC combined with EPIC. With the cavity detuned, we obtain $13.9\pm1.9~\mathrm{s}$ and $75\pm9~\mathrm{s}$, respectively. A similar agreement is found for the localization of the atom along the cavity axis. EPIC reduces the standard deviation of the position distribution from $0.82\pm0.05~\mu\mathrm{m}$ to $0.26\pm0.07~\mu\mathrm{m}$ with the resonant cavity, and from $1.04\pm0.07~\mu\mathrm{m}$ to $0.20\pm0.04~\mu\mathrm{m}$ with the detuned cavity. The uncertainties are obtained by bootstrap resampling of the atoms, with $50$ to $71$ atoms per data set. The two configurations give comparable results, indicating that the cooling does not rely on the resonant atom--cavity interaction. The absolute trapping times differ from those of Fig.~\ref{fig:Fig3}, which were recorded at $B\simeq0$. The magnetic field mainly reduces the trapping time with PGC alone, which is known to be sensitive to magnetic fields, whereas the trapping time with EPIC remains compatible with that of Fig.~\ref{fig:Fig3} within the uncertainties. EPIC is thus effective both with and without a magnetic field, and the lifetime enhancement is even larger in its presence.

\label{supplement}

\end{document}